\documentclass[11pt]{article}
\usepackage{fullpage}
\usepackage{algorithm}
\usepackage[numbers]{natbib}
\usepackage{booktabs}
\usepackage{hyperref}
\usepackage{algorithm}
\usepackage{algpseudocode}
\usepackage{amsmath,amssymb,amsthm,mathtools,thmtools,thm-restate}
\usepackage{thmtools}
\usepackage[most]{tcolorbox}

\newcommand{\BibTeX}{\rm B\kern-.05em{\sc i\kern-.025em b}\kern-.08em\TeX}
\newcommand{\MMS}{\text{MMS}}
\newcommand{\Rset}{\mathcal{R}}
\newcommand{\Cset}{\mathcal{C}}

\newtheorem{theorem}{Theorem}
\newtheorem{lemma}{Lemma}

\theoremstyle{definition}
\newtheorem{definition}{Definition}

\usepackage{authblk}

\title{Possibilities and Barriers in Restoring Maximin Share Fairness Through Cost-Sensitive Sharing}

\author[1]{Kai Jie Wong\textsuperscript{*}}
\author[2]{Rong Luan\textsuperscript{*}}
\author[1]{Arpita Biswas}

\DeclareRobustCommand{\AuthorEmail}[1]{%
  {\small\href{mailto:#1}{\nolinkurl{#1}}}%
}

\DeclareRobustCommand{\AuthorEmailRow}{%
  \\[2pt]%
  \AuthorEmail{kaijie.wong@rutgers.edu}\quad
  \AuthorEmail{luan0020@e.ntu.edu.sg}\quad
  \AuthorEmail{a.biswas@rutgers.edu}%
}

\affil[1]{Rutgers University}
\affil[2]{Nanyang Technological University\AuthorEmailRow}
\date{}

\begin{document}
\maketitle 

\renewcommand{\thefootnote}{*}
\footnotetext{These authors contributed equally.}




\begin{abstract}
We study the problem of fairly allocating indivisible goods among agents with competing preferences in the cost-sensitive \(k\)-sharing setting. Here, each good may be shared among at most $k$ out of $n$ agents, and sharing incurs a utility cost. We consider the maximin share (MMS) as a classical fairness criterion. It is well known that exact MMS allocations can fail to exist without sharing, even for three agents. However, prior work shows that MMS is guaranteed with cost-free pairwise ($k=2$) sharing and, under equal-share costs, when $n$ is even and $k\ge n/2$. In this work, we establish a separation for the existence of MMS under additive utilities in cost-sensitive shared settings. (1)~We first show that pairwise sharing, $k=2$, with sharing cost at most \(1/3\), is enough to guarantee exact MMS. (2)~We further show that for three agents, pairwise sharing under equal-share costs restores the MMS guarantee. (3) Finally, we establish that limited cost-sensitive sharing does not universally restore the MMS guarantee under equal-share costs. In particular, we construct instances to refute the universal existence of exact MMS allocations for each $n\geq 4$ and $k\leq (\sqrt{n}-1)$. Together, these results characterize the possibilities and barriers of limited cost-sensitive sharing for restoring fairness guarantees in multi-agent environments.
\end{abstract}

\section{Introduction}

Fair division studies how scarce resources can be allocated among $n$ agents with competing preferences while providing rigorous fairness guarantees. When resources are indivisible---such as laboratory equipment, computing devices, or machines---even canonical fairness guarantees can become unattainable, such as \textit{proportional share}~\cite{steinhaus1948problem}, which requires each agent to receive at least $1/n$ of her value for all the resources. If there is a single indivisible resource and two agents value it positively, allocating it to one agent leaves one agent empty-handed, not achieving her proportional share.  
This motivates fairness guarantees based on what each agent can reasonably secure for herself while distributing indivisible resources. A central such notion is the maximin share (MMS), introduced by~\citet{budish2011}. The MMS-value of an agent is the maximum value she can guarantee by partitioning the resources into $n$ bundles and then receiving their least-valued bundle. This formalizes a pessimistic cut-and-choose guarantee---where an agent partitions the resources and assumes that everyone else chooses before her. An exact MMS allocation guarantees every agent at least their MMS-value.

Unfortunately, even exact MMS allocations are not always guaranteed to exist, even when there are only three agents with nonnegative additive valuations~\cite{journals/jacm/KurokawaPW18}.
Subsequent counterexamples sharpen this impossibility quantitatively, through a sequence of increasingly sophisticated techniques~\cite{conf/wine/FeigeST21,ezra2026improvedimpossibilityboundsmaximin}. This has motivated a vast literature on approximate MMS allocations, where each agent receives at least a constant fraction of their MMS value. Through a sequence of advances, the best-known approximate guarantee has improved from $2/3$ to $7/9$~\cite{journals/jacm/KurokawaPW18,journals/mor/GhodsiHSSY21,journals/ai/GargT21,conf/soda/AkramiG24,conf/soda/HeidariKSS26,journals/corr/abs-2511-13056}. These results raise a complementary question: \textit{rather than weakening the fairness guarantee, can we leverage flexibility in allocation environments to restore exact MMS guarantee for all agents?}

Several approaches have been shown to restore exact MMS by introducing resource duplication~\cite{journals/corr/abs-2502-03789,journals/corr/abs-2502-09377}, fractional divisibility~\cite{SandomirskiySegalHalevi2022,BismuthBliznetsSegalHalevi2024}, subsidies~\cite{conf/ijcai/WuX025}, and limited cost-sensitive sharing~\cite{conf/ifaamas/SalavcovaCB26}. Limited cost-sensitive sharing offers a practical form of flexibility in allocation. In many practical scenarios, resources are physically indivisible, but their access could be shared among up to a limited number of users at a small cost. For example, a laboratory instrument can serve a fixed number of research groups, but recalibration and reconfiguration during handovers can slightly diminish its effective utility for each research group, compared to using it exclusively. Therefore, the challenge is to understand whether the flexibility gained through sharing can overcome the impossibility of exact MMS despite the utility losses it incurs under various cost models. 

In the cost-sensitive $k$-sharing setting, each resource may be assigned to at most $k<n$ agents under various cost models, including \textit{equal-share cost}---each recipient retains $1/s$ of their value for the resource when the resource is shared among $s\leq k$ agents. \citet{conf/ifaamas/SalavcovaCB26} provide approximate MMS guarantees in this setting and also show that, under equal-share costs, exact MMS exists when the number of agents is even and $k\geq n/2$. They also note that the resource duplication setting~\cite{journals/corr/abs-2502-03789,journals/corr/abs-2502-09377} is equivalent to the fully-shared cost-free $2$-sharing, and therefore, existing results imply universal existence of exact MMS when $k=2$ and cost of sharing is zero. This leaves open questions on the existence of exact MMS for other cost models and any number of agents. 


While the equal-share cost model is natural when the value of a resource is divided proportionally among its users, sharing costs need not always take this form. For example, two research groups sharing a laboratory equipment may retain more than half of their value for the equipment, since the inconvenience from sharing may be substantially smaller than under equal-share costs. This motivates considering more general sharing costs; in the pairwise-sharing case ($k=2$), we parameterize this by a cost $t$, so that each agent retains a $(1-t)$-fraction of a shared good’s value.

Motivated by these considerations, we ask: 
\emph{For a fixed sharing limit $k$, how large can the sharing cost be while still guaranteeing the existence of exact MMS allocations, and when does such a guarantee become impossible?}

\subsubsection*{Our Contribution.}
We establish a quantitative separation for exact MMS existence in cost-sensitive shared settings, demonstrating when the sharing limit and sharing cost restore exact MMS allocations and when it fails.
Throughout, valuations are nonnegative and additive, and MMS values are computed from the original instance before sharing, as considered in the prior literature on resource sharing and duplication~\cite{journals/corr/abs-2502-03789,conf/ifaamas/SalavcovaCB26,conf/ijcai/WuX025,BismuthBliznetsSegalHalevi2024,SandomirskiySegalHalevi2022}. Table~\ref{tab:known} presents a summary of the existing and new results for cost-sensitive $k$-sharing setting.  Our main results are:\\

\paragraph{(1) \textbf{Exact MMS exists under $2$-sharing with a sharing cost of $\mathbf{1/3}$}}~(Section~\ref{sec:sharing-cost}; Theorem~\ref{thm:main}). This result extends the exact MMS guarantee for cost-free sharing to settings with strictly positive utility losses. The proof uses a modified version of the lone-divider style algorithm, where in every iteration a `lone divider' (agent) partitions the remaining resources into \textit{copy-feasible} `acceptable' bundles, and an envy-free matching assigns one acceptable bundle to each matched agent. A bundle is \textit{acceptable} when it is worth a certain value more than MMS (detailed in Section~\ref{sec:sharing-cost}). The main technical challenge is to ensure that any remaining agent can partition the remaining resources into enough acceptable bundles, despite earlier allocations and the copy-feasibility constraints. We establish this through three load-balancing lemmas and a cyclic sharing argument. Envy-free matching preserves the conditions needed for subsequent acceptable allocations, while the acceptability criterion ensures a surplus required to absorb a sharing cost of up to \(1/3\).\\
    
\paragraph{(2) \textbf{Exact MMS exists under equal-share $2$-sharing among three agents}}~(Section~\ref{sec:n=3}; Theorem~\ref{thm:three-agents}). We establish that the classical three-agent non-existence of MMS disappears in the equal-share $2$-sharing setting. Our proof relies on one agent to find an MMS partition, followed by $2$-sharing of specific bundles among the other two agents.  Previously, only approximate-MMS guarantees were known under equal-share 2-sharing.\\
    
\paragraph{(3) \textbf{Exact MMS may not always exist under equal-share costs}}~(Section~\ref{sec:impossibility}; Theorem~\ref{thm:impossibility}). We establish that, for every \(n\geq 4\) and \(k\leq (\sqrt{n}-1),\) there are instances admitting no \(k\)-sharing MMS allocation under equal-share costs (Theorem~\ref{thm:impossibility}). The proof uses a non-trivial construction of a matrix-based counterexample that accommodates fractional allocation patterns permitted by sharing. The values are structured such that every hypothetical shared allocation satisfying MMS is forced to be incompatible with the sharing limit. In other words, there is no allocation that ensures MMS for all agents. Together with our positive result, the non-existence result establishes a separation: pairwise sharing universally restores MMS with a one-third sharing cost, but can fail with a one-half sharing cost for nine agents.

\begin{table}[t]
	\caption{Summary of existing and new results on exact MMS in the cost-sensitive $k$-sharing allocation problem}
	\label{tab:known}
	\begin{tabular}{ccl}\toprule
		\textit{Sharing limit} & \textit{Cost model} & \textit{Exact MMS result} \\ \midrule
		\(k=2, \text{any } n\) & \(t=0\) & exists  \cite{journals/corr/abs-2502-03789,journals/corr/abs-2502-09377} \\
        \(k=2, n= 4\) & \(t\leq 1/2\) & exists \cite{conf/ifaamas/SalavcovaCB26}\\
		\(k=2, \text{any } n\) & \(0\leq t\leq 1/3\) & exists (Theorem~\ref{thm:main})\\
        \(k=2, n\geq 5\) & \(1/3<t<1/2\) & exact threshold open \\ 
        \midrule
        \(k=2,n=3\) & equal-share & exists (Theorem~\ref{thm:three-agents}) \\
        \(k\geq n/2, n\) even & equal-share & exists \cite{conf/ifaamas/SalavcovaCB26} \\
        \(k\leq \lfloor\sqrt{n}\rfloor-1, n\geq 4\) & equal-share & not guaranteed (Theorem~\ref{thm:impossibility}) \\
        \(\lfloor\sqrt{n}\rfloor-1< k<n/2, n\geq4\) & equal-share & open\\
        \bottomrule
	\end{tabular}
\end{table}
\subsection{Related Work}

The literature on fair allocation of indivisible goods is vast and continues to develop rapidly. We refer the reader to the comprehensive surveys by \citet{aziz2022survey} and \citet{amanatidis2023survey}.

The well-studied fairness notion of maximin share (MMS)~\cite{budish2011}, generalizes the divide-and-choose principle to an arbitrary number of agents. However, exact MMS allocations can fail for any number of agents $n\geq3$, even under additive valuations~\cite{journals/jacm/KurokawaPW18}. Subsequent constructions strengthen the impossibility results quantitatively: examples with three agents and nine goods~\cite{conf/wine/FeigeST21}, and four agents and eleven goods~\cite{ezra2026improvedimpossibilityboundsmaximin}, bound the best-possible MMS approximation ratio by $39/40$ and $20/21$, respectively. The same line of work strengthens the asymptotic shortfall from $1/n^4$ to $\Omega(1/(\log n)^2)$.

A substantial body of literature studies multiplicative approximation, guaranteeing each agent a fraction of her MMS. Approximate guarantees progressed from $2/3$ to $3/4$, then to $3/4+1/(12n)$ and the constant improvement $3/4+3/3836$~\cite{journals/jacm/KurokawaPW18,journals/mor/GhodsiHSSY21,journals/ai/GargT21,conf/soda/AkramiG24}. Further work obtains approximation ratios of $10/13$ \cite{conf/soda/HeidariKSS26}, and more recently $7/9$ with an FPTAS achieving $7/9-\varepsilon$~\cite{journals/corr/abs-2511-13056}. MMS allocations have also been studied under restricted instances. Examples include MMS existence with $m\leq n+5$ goods, and $m\leq n+c$ for fixed $c$ and sufficiently large $n$~\cite{conf/wine/FeigeST21,conf/ijcai/Hummel23}, or when agents have personalized bivalued valuation functions~\cite{journals/corr/abs-2608-15822}. 

Prior results have investigated how limited divisibility, duplication of goods, subsidies, and limited cost-sensitive sharing help in restoring exact MMS guarantee. \citet{SandomirskiySegalHalevi2022} and \citet{BismuthBliznetsSegalHalevi2024} consider fractional divisibility while limiting the amount of sharing, focusing on proportionality, envy-freeness, or equitability as fairness notions. Their proportionality guarantee implies an exact MMS guarantee with at most $n-1$ shared goods when arbitrarily fractional shares are permitted. \citet{journals/corr/abs-2502-03789} show that, for additive valuations, allowing at most one additional copy of each good suffices for exact MMS, while \citet{journals/corr/abs-2502-09377} show that at most $n-2$ additional copies in total suffice. Monetary subsidies offer another form of compensation. For three agents with additive valuations,~\citet{conf/ijcai/WuX025} show that a total subsidy of $1/6$ suffices to meet every agent's MMS when each good has value at most one to every agent. \citet{conf/ifaamas/SalavcovaCB26} introduce cost-sensitive sharing, and show that exact MMS allocations can be computed for any even number of agents $n$ when the sharing limit is $k\geq n/2$. They present a shared bag-filling algorithm that achieves a $\min\{1,(1-C)(k-1)\}$-MMS guarantee under any general cost model, where $C$ is the maximum sharing cost. This yields $(k-1)/k$-MMS under equal-share costs (where $C:=1-1/k$), and exact MMS under sufficiently low costs. Although these results show that sufficiently high sharing limit may restore the existence of MMS allocations in restricted settings, we provide a clearer separation. In particular, we establish exact MMS for $n=3$ agents and $k=2$, improving the previously known approximation of $1/2$-MMS (using Alg.~1 in \cite{conf/ifaamas/SalavcovaCB26}) and 1-out-of-4 MMS (using the odd $n$ result in \cite{conf/ifaamas/SalavcovaCB26}). Further, for $k=2$, our work implies that MMS allocations exist for sharing cost $\leq 1/3$ and may not exist when cost $\geq 1/2$. More generally, we show that equal-share MMS may not be guaranteed for $n\geq 4$ and $k\leq \sqrt{n}-1$, providing a substantial advancement to the existing knowledge on the existence of MMS fairness. 

The \textit{cost-free} sharing setting, if further restricted to requiring every good to be \textit{fully shared} by exactly \(k\) agents, falls within the traditional cardinality-constrained setting. In the standard cardinality-constrained model, goods are partitioned into categories, each having a constraint on how many goods from that category can be allocated to an agent. MMS has been studied under cardinality constraints, where the MMS value is defined over feasible partitions. ~\cite{Suksompong2021,BiswasPayanSenguptaViswanathan2023}. Assuming a feasible allocation exists, polynomial-time guarantees for additive valuations improve from $1/3$ to $1/2$; a $2/3$ guarantee is available for the special case of a single bound on bundle size~\cite{conf/ijcai/BiswasB18,journals/aamas/HummelH26}. 
Prior work has noted a connection between the MMS fairness in \textit{cardinality-constrained maximin share} and the \textit{Shared-MMS (SMMS)} fairness notion~\cite{conf/ifaamas/SalavcovaCB26} in fully-shared settings, and showed that SMMS may not always exist even under cost-free 2-sharing. However, SMMS is defined over all admissible $k$-sharing allocations, and the SMMS impossibility result does not directly imply impossibility of achieving the original MMS allocation. 

\section{Preliminaries}
A discrete fair allocation instance is typically represented as a tuple $I=(N,M,v)$, where $N$ denotes a set of $n$ agents, $M$ a set of $m$ indivisible goods, and $v=(v_1,\ldots,v_n)$ denotes the agents' valuation
profile, where each $v_i(S)$ specifies the value of a bundle $S\subseteq M$ for an agent $i\in N$. We consider \emph{non-negative additive valuations}, under which, for each agent $i\in N$, $v_i(S)=\sum_{g\in S}v_i(g)$ for all $S\subseteq M$ and $v_i(g)\geq 0\text{ for all } g\in M.$ The goal is to find an allocation $A=(A_1,\ldots,A_n)$, an $n$-partition of $M$, that satisfies the desired fairness requirements. A well-studied fairness notion for discrete fair division is maximin share (MMS)~\cite{budish2011}. An allocation $A$ satisfies MMS if every agent $i$ receives a bundle whose value is
at least their MMS-value, denoted by $\MMS_i^n(M)$; that is, for all agents $i\in N$,
\begin{equation}\label{def:mms}
v_i(A_i)\geq \MMS_i^n(M)
:=
\max_{(A_1,\ldots,A_n)\in\mathcal{A}^n(M)}
\min_{j\in[n]} v_i(A_j),
\end{equation}
where $\mathcal{A}^n(M)$ denotes the set of all $n$-partitions of $M$. In other words, $\MMS_i^n(M)$ is the maximum value that agent $i$ can guarantee for themselves by partitioning the goods into $n$ bundles and subsequently receiving the least-valued bundle. This notion is also referred to as the \emph{1-out-of-$n$ MMS}. When it is clear from the context, we abbreviate
$\MMS_i^n(M)$ by $\MMS_i$. Throughout the paper, we use $[x]$ to denote $\{1,2,\ldots, x\}$ for any positive integer $x$.

In this work, we investigate MMS fairness in the cost-sensitive $k$-sharing setting~\cite{conf/ifaamas/SalavcovaCB26}, where each good may be shared by up to $k$ agents at a sharing cost. Formally,

\begin{definition}[\cite{conf/ifaamas/SalavcovaCB26}]
    A \(k\)-sharing allocation is denoted by a tuple \(A=(A_1,\dots,A_n)\) where the bundles \(A_i\subseteq M\) satisfy two properties, namely (1) \(k\)-limited shareability: \(\cap_{i\in S}A_i=\emptyset,\) for every group \(S\subseteq N\) of size \(|S|>k\) and (2) completeness: \(\cup_{i\in N}A_i=M\).
\end{definition}

Let \(N_g(A):=\{i\in N:g\in A_i\}\) be the set of agents sharing a good \(g\) under allocation \(A\). By \textit{k-limited-shareability,} \(|N_g(A)|\leq k\) for all \(g\in M.\) A \(k\)-sharing allocation is \textit{fully-shared} if \(|N_g(A)|=k\) for all goods \(g\in M.\) 
We consider \emph{goods-based} cost models, in which the fractional sharing cost depends only on the number of agents sharing a good. Let $c:[k] \to [0,1]$ denote the sharing-cost function, with $c(1) = 0$. Given a \(k\)-sharing allocation \(A=(A_1,\ldots,A_n)\), each agent \(i\in N_g(A)\) retains a fraction \(\left(1-c(|N_g(A)|)\right)\) of her original value for good \(g\). Thus, the utility of agent \(i\) under allocation \(A\) is
\[
u_i(A)=\sum_{g\in A_i}\left(1-c(|N_g(A)|)\right)\cdot v_i(g).
\]
One natural cost function is the \emph{equal-share cost}, defined by \(c(s)=\left(1-\frac{1}{s}\right)\) for \(s\in[k]\). Under this model, each agent receiving a good \(g\) obtains exactly a \(1/|N_g(A)|\) fraction of her original value \(v_i(g)\).

A \(k\)-sharing allocation \(A\) of a set of goods \(M\) achieves MMS if
\[
u_i(A)\geq \MMS_i^n(M)
\qquad\text{for all } i\in N.
\]
Note that \(\MMS_i^n(M)\) is defined with respect to the original instance \textit{without} sharing, as in Eq.~(\ref{def:mms}). Thus, sharing affects the utility \(u_i(A)\) of an agent under the allocation \(A\), but does not change the desired MMS threshold for the agents.

We write \((N,M,k,v,c)\) to denote a cost-sensitive \(k\)-sharing fair allocation instance, and we call it a \textit{normalized instance} if \(\MMS_i=1\) and \(v_i(g)<1\) for all \(i\in N,g\in M.\)

The following lemma follows from standard reductions used in the MMS literature~\cite{journals/mor/GhodsiHSSY21,conf/wine/FeigeST21}, which have also been applied to the sharing setting \cite{conf/ifaamas/SalavcovaCB26}.
\begin{restatable}{lemma}{scale}\label{lemma:normalized}
    A \(k\)-sharing MMS allocation with costs $c(\cdot)$ exists for every instance  \(I=(N,M,k,v,c)\) if a \(k\)-sharing MMS allocation exists for every normalized instance  \(I'=(N',M',k,v',c)\), where \(\MMS_i^{|N'|}(M')=1\) under $v'$ and \(v'_i(g)<1\) for all \(i\in N',g\in M'\).
\end{restatable}
\begin{proof}[\emph{Proof-Sketch}]
    The key idea is to exploit the scale invariance of MMS: multiplying all values of an agent by the same positive constant does not affect the existence of an MMS allocation. 
    The detailed proof is deferred to Appendix~\ref{appendix},
\end{proof}

In subsequent sections, we assume normalized instances and establish how the sharing limit $k$ and sharing cost $c$ affect the existence of MMS allocations. 

\section{MMS under 2-sharing and $1/3$ sharing cost}\label{sec:sharing-cost}
In this section, we focus on pairwise sharing or $2$-sharing, where each good is allowed to be shared by at most two agents. Here, the cost model can be characterized by a single fraction $t\in[0,1]$. Specifically, for an allocation $A$ satisfying $2$-shareability and completeness, we define
\[
c\bigl(|N_g(A)|\bigr):=
\begin{cases}
0, & \text{if } |N_g(A)|=1,\\
t, & \text{if } |N_g(A)|=2.
\end{cases}
\]
Observe that $t=0.5$ corresponds to the\textit{ equal-share} cost model. For $t<0.5$, each agent sharing a good $g$ retains a $(1-t)$-fraction of its value, which is strictly greater than the $1/2$-fraction retained under the equal-share cost model.

For 2-sharing, the case \(n\le 2\) is immediate. We therefore focus on \(n\ge 3\) in the subsequent analysis.


When $t=0$, exact MMS allocations under non-negative additive valuations are known to exist with (cost-free) pairwise sharing~\cite{journals/corr/abs-2502-03789}. The construction duplicates every good and imposes a cardinality constraint allowing each agent to receive at most one of its two copies. Let us call this a \textit{copy-feasible} allocation (we define it again below). If agent \(i\)'s MMS in the original instance is 1 (normalized instance), then her MMS in the duplicated instance is at least 2. Since a $1/2$-MMS allocation can always be computed in a cardinality-constrained setting~\cite{journals/aamas/HummelH26}, it recovers exact MMS in the original instance, ensuring $u_i(A)=\sum_{g\in A_i} v_i(g)\geq 1$.

\textbf{Extending the $t=0$ result to $t>0$ is non-trivial}. The (1/2)-MMS copy-feasible allocation~\cite{journals/corr/abs-2502-03789} no longer ensures a utility of at least 1 when $0<t<1$, since $u_i(A) = \sum_{g\in A_i}(1-t)v_i(g)$. Recovering exact MMS by this construction requires the total value $\sum_{g\in A_i}v_i(g)$ of at least $1/(1-t)$, which is $3/2$ when $t=1/3$.

\textbf{Our key technical contribution for any $t\in [0, 1/3]$ is an iterative procedure that maintains sufficient value for the remaining agents and subsequently ensures exact MMS.} The procedure adapts the \textit{lone-divider framework} \cite{journals/isci/Aigner-HorevS22} by starting with a cyclic arrangement of MMS bundles, and relies on load-balancing arguments to reconstruct, after earlier allocations, enough copy-feasible bundles worth at least $3/2$ to the current divider $i$. By guaranteeing a total value of \(3/2,\) there is enough surplus to absorb a sharing of up to \(1/3\) and still attain exact MMS for all agents.  

We now formally define the transformed instance obtained by duplicating the goods and imposing copy-feasibility, along with the notations used throughout the proof.


\paragraph{Duplication and copy-feasibility.} Given a fair allocation instance \(I=(N,M,v)\), we define the \textit{duplicated instance} as \(I^D=(N,\tilde{M}, \tilde{v})\) where \(\tilde{M}=M\times \{1,2\}\) (duplicated goods), and \(\tilde{v}=(\tilde{v_1},\dots,\tilde{v_n})\) are additive valuations defined by \(\tilde{v}_i((g,j)):=v_i(g)\) for all $i\in N$ and $(g,j)\in \tilde{M}.$ We say that a bundle \(B\subseteq \tilde{M}\) is \textit{copy-feasible} if it contains at most one copy of every original good, i.e. $\forall g\in M, |B\cap\{(g,1),(g,2)\}|\leq 1.$ An allocation \(B=(B_1,\dots,B_n)\) is \textit{copy-feasible} if every \(B_i\) is copy-feasible. A complete allocation of copies is a partition of $\tilde{M}$; copy-feasibility therefore assigns the two labeled copies of each good to distinct agents. The following lemma allows us to translate between copy-feasible allocations for duplicated instances, and $2$-sharing allocations with sharing cost $t.$

\begin{restatable}{lemma}{valuebound}\label{lemma:duplication}
    Fix $0\leq t <1$. Given a normalized fair allocation instance $I=(N,M,v)$, let \(B=(B_1,\dots,B_n)\) be a complete copy-feasible allocation for the duplicated instance \(I^D=(N,\tilde{M},\tilde{v}).\) If \(\tilde{v}_i(B_i)\geq \frac{1}{1-t}\) for all \(i\in N,\) then a 2-sharing MMS allocation exists for \(I\) with sharing cost \(t<1.\)
\end{restatable}

\begin{algorithm}[!h]
    \caption{Copy-feasible Lone Divider: to find a 2-sharing exact MMS allocation when sharing cost is \(\frac{1}{3}\).}\label{alg:main}
    \begin{algorithmic}[1]
        \Require Duplicated instance \(I^D=(N,\tilde{M},\tilde{v})\) of instance \(I,\) and \(|N|\geq 3\).
        \Ensure Output a complete copy-feasible allocation $B$ of $\tilde{M}$ where $\tilde{v}_i(B_i) \geq 3/2$ for every agent $i \in N$.
        \State \(N'\gets N,\tilde{M}'\gets \tilde{M}\) \Comment{Remaining agents and goods}
        \While{\(|N'|\geq 2\)}
        \State Select an agent \(i\in N'\) to divide the remaining goods in \(\tilde{M}'\) into \(|N'|\) copy-feasible bundles \(X=(X_1,\dots,X_{|N'|}),\) each of value \(\geq \frac{3}{2}\) to \(i.\) \Comment{Lemma~\ref{lemma:main}}\label{line:divider}
        \State Find a nonempty envy free matching \(\mathcal{M}\) in the threshold graph \(G_{N',X}(3/2).\) \Comment{Lemma~\ref{lemma:matching}} \label{line:graph}
        \For{each \((j,X_k)\in\mathcal{M}\)}
        \State Allocate $B_j := X_k$ to agent $j$
        \State \(N'\gets N'\setminus \{j\}\)
        \State \(\tilde{M}'\gets \tilde{M}'\setminus X_k\)
        \EndFor
        \EndWhile
        \If{\(N'\neq \emptyset\)} \Comment{one agent remaining}
        \State Let \(S\subseteq \tilde{M}'\) be a maximal copy-feasible subset \Comment{Lemma~\ref{lemma:last-agent}}
        \State Assign $B_i := S$ to the remaining agent $i$, and add the copies in \(\tilde{M}' \setminus S\) to other agents' bundles arbitrarily while maintaining copy-feasibility. \label{line:last-agent}
        \EndIf
    \end{algorithmic}
\end{algorithm}

We now present an algorithm, called \textit{Copy-feasible Lone Divider}, that takes as input a duplicated instance, $I^D$, of a fair allocation instance $I$ with $n\geq 3$ agents and iteratively allocates each agent $i$ a copy-feasible bundle $B_i$ such that \(\tilde{v}_i(B_i)\geq \frac{3}{2}\) (by Lemma~\ref{lemma:duplication}, this corresponds to a 2-sharing MMS allocation with sharing cost \(t=\frac{1}{3}\)). 

In order to describe the algorithm, we require the following definitions:

\begin{definition}[Threshold graph]
    Given a set of agents $N$ and a set of bundles $X=(X_1,\dots,X_|N|),$ the \textit{$t$-threshold graph} $G_{N,X}(t)$ is a bipartite graph between the agents $N$ and bundles $X,$ with an edge between agent $j$ and bundle $X_k$ iff $v_j(X_k)\geq t.$
\end{definition}

\begin{definition}[Envy-free matching]
    Given a threshold graph $G_{N,X}(t),$ a matching $\mathcal{M}$ is called \textit{envy-free,} if for every unmatched agent $j$ and matched bundle $X_k,$ we have $v_j(X_k)<t,$ i.e. there is no edge between $j$ and $X_k.$
\end{definition}

Let \(N'\) denote the set of remaining agents yet to be allocated a bundle. Initially, \(N'=N\). The algorithm starts by selecting an arbitrary agent \(i\) as the ``lone divider" to partition the remaining goods $\tilde{M}'$ into copy-feasible bundles \(X=(X_1,\dots,X_{|N'|})\) where \(\tilde{v}_i(X_j)\geq \frac{3}{2}\) for all \(j\in [|N'|].\)
The main technical challenge is to prove that, for any chosen agent, there exists a partition in which every bundle has value at least \(3/2\) at this step; stated in Lemma~\ref{lemma:main}. This is our loop invariant.

Next, we find an envy-free matching in the threshold graph $G_{N',X}(3/2).$ It is known that a non-empty envy-free matching always exists in this case \cite{journals/isci/Aigner-HorevS22}; we formally state this in Lemma~\ref{lemma:matching}. 
Consequently, every matched agent receives a copy-feasible bundle worth at least $3/2$, while every unmatched agent values each allocated bundle $X_j$ strictly below $3/2$. Non-empty matching  ensures that the number of remaining agents strictly decreases and the procedure terminates after at most $n-1$ rounds. All matched agents and their corresponding bundles are removed before the next iteration, and the lone divider procedure is repeated over all remaining goods and agents. 

Finally, when \(|N'|<2,\) the procedure terminates. If all agents are already matched ($N'=\emptyset$), then we are done. If there is one agent remaining, we assign to that agent a maximal copy-feasible subset of the remaining goods (that is, we take exactly one copy of every unassigned good). Assign each leftover copy to any previously allocated agent; its twin copy lies in $S$, so copy-feasibility is preserved. Lemma~\ref{lemma:last-agent} states that the last agent receives a bundle of value at least $3/2$. 

The proof of Lemma~\ref{lemma:main} (required for Line~\ref{line:divider} of Algorithm~\ref{alg:main}) uses the following three load balancing lemmas.

\begin{lemma}\label{lemma:two-bundles}
Let \(R\subseteq \tilde{M}\). For any agent $i\in N$, \(R\) can be partitioned into two copy-feasible bundles whose total value differ by at most 1.
\end{lemma}
\begin{proof}
Fix an agent $i\in N$. Initialize two empty bundles \(B_1,B_2\), and process goods one at a time while maintaining the invariant that \(|\tilde{v}_i(B_1)-\tilde{v}_i(B_2)|=\max(\tilde{v}_i(B_1),\tilde{v}_i(B_2))-\min(\tilde{v}_i(B_1),\tilde{v}_i(B_2))\leq 1\), as follows. If the current good \(g\) has no duplicate in \(R,\) place it in the currently lower-valued bundle. Clearly, $\min(\tilde{v}_i(B_1),\tilde{v}_i(B_2))$ can't decrease and \(\max(\tilde{v}_i(B_1),\tilde{v}_i(B_2))\) can increase by at most one since \(\tilde{v}_i(g)<1\); hence the invariant is preserved. If a good \(g\) has a duplicate in \(R,\) put one copy in each bundle. Since \(\tilde{v}_i((g,1))=\tilde{v}_i((g,2)),\) \(|\tilde{v}_i(B_1)-\tilde{v}_i(B_2)|\) remains the same. Clearly, the resulting bundles are copy-feasible.
\end{proof}

\begin{lemma}\label{lemma:minimal}
    Fix any \(i\in N.\) Let \(B\subseteq \tilde{M}\) be such that \(\tilde{v}_i(B)\geq \frac{3}{2}\) and, for any \(B'\subsetneq B, \tilde{v}_i(B')<\frac{3}{2}.\) Then, $\frac{3}{2}\leq \tilde{v}_i(B) < \frac{9}{4}$.
\end{lemma}
\begin{proof}
Since \(\tilde{v}_i(g)<1\), we have \(|B|\geq 2.\)
If \(|B|=2,\) then \(\tilde{v}_i(B)<2<\frac{9}{4}\) holds. If \(|B|\geq 3,\) note that \(\tilde{v}_i(B)-\tilde{v}_i(x)<\frac{3}{2}\) for each \(x\in B\). Summing over all inequalities yields
\[
 (|B|-1)\tilde{v}_i(B)<\frac32 |B| \implies
 \tilde{v}_i(B)<\frac{3|B|}{2(|B|-1)}\leq\frac94.
\]
\end{proof}

\begin{lemma}\label{lemma:load-balancing}
        Let \(R\subseteq \tilde{M}\). Fix an agent $i \in N$. Suppose \(\tilde{v}_i(R)>\frac{9}{4}s\) where \(s\geq 2\) is an integer. Then, we can partition \(R\) into \(s\) copy-feasible bundles, each of value at least \(\frac{3}{2}.\)
\end{lemma}

\begin{proof}
    We maintain a pool of items from which \(r\) copy-feasible bundles remain to be produced, such that the value of remaining items is always \(>\frac{9}{4}r.\) Initially, \(r=s\). When \(r\geq 3,\) let \(S\) be a maximal copy-feasible subset of the unassigned goods, that is, \(S\) contains exactly one copy of every unassigned good. Then, \(\tilde{v}_i(S)>\frac{9}{8}r\geq \frac{27}{8}>\frac{3}{2}.\) Initialize $S'$ as $S$ and repeatedly remove any item $x\in S'$ for which $\tilde v_i(S'\setminus\{x\})\geq 3/2$.
The process terminates with a bundle $S'\subseteq S$ satisfying
$\tilde v_i(S')\geq \frac32$, and $
\tilde v_i(S'\setminus\{x\})<\frac32
\quad\text{for every }x\in S'.
$

Then, by Lemma~\ref{lemma:minimal}, \(\tilde{v}_i(S')\leq \frac{9}{4}.\) Making $S'$ one of the copy-feasible bundles from $R$ ensures a remaining value $\tilde{v}_i(R\setminus S') >\frac{9}{4}(r-1),$ preserving the invariant for the next iteration with remaining $r-1$ bundles to be produced. After \(s-2\) bundles have been removed, the remaining value is \(>\frac{9}{2}.\) We can apply Lemma~\ref{lemma:two-bundles} to the remaining set of goods. Since they differ in value by at most 1, the smaller-value bundle has value at least \(\frac{9/2-1}{2}=\frac{7}{4}>\frac{3}{2}.\)
\end{proof}

We now establish that, after \(b \leq n-2\) agents have already been assigned bundles in the while loop, Line~\ref{line:divider} of Algorithm~\ref{alg:main} is always able to execute, that is, any arbitrary agent \(i\in N'\) can be the next lone divider who can create $|N'|$ bundles each with value $\geq 3/2$.

\begin{lemma}\label{lemma:main}
    Let \(n\geq 3\) and $0\leq b\leq n-2$. Fix $i\in [n]$. Let \(D_1,\dots,D_b\subseteq \tilde{M}\) be pairwise disjoint copy-feasible bundles where \(\tilde{v}_i(D_j)< \frac{3}{2}\) for each \(j\in [b].\) Let \(D:=\cup_{j=1}^b D_j.\) Then \(\tilde{M}\setminus D\) can be partitioned into \(n-b\) copy-feasible bundles, each of value at least \(\frac{3}{2}\). In other words, Line~\ref{line:divider} of Algorithm~\ref{alg:main} always executes. 
\end{lemma}

\begin{proof}    
    Let $n\geq 3$ and let \(B=(B_1,\dots,B_n)\) be a 1-sharing MMS-partition of the original goods set \(M\) for the fixed agent $i$. Thus $v_i(B_j)\geq 1$ for every $j\in [n]$. Construct a copy-feasible partition \(P=(P_1,\dots,P_n)\) of \(\tilde{M}\), by setting, for every \(j \in [n-1]\),
    \[
    P_j:=(B_j, 1)\cup (B_{j+1},2)\qquad \text{and}\qquad P_n:=(B_n, 1) \cup (B_{1}, 2).
    \]
    Moreover,  for all \(j\in [n]\), we have
    \[
    \tilde{v}_i(P_j)=v_i(B_j)+v_i(B_{(j\bmod n)+1})\geq 2
    \]

    If \(b=0,\) then we are done, since \(2\geq \frac{3}{2}.\) Thus, assume \(b\geq 1.\) Given pairwise disjoint copy-feasible bundles \(D_1,\dots,D_b\subseteq \tilde{M}\) with \(\tilde{v}_i(D_j)< \frac{3}{2}\) and  \(D:=\cup_{j=1}^b D_j\),  define the remnants \(R_j:=P_j\setminus D\) for all \(j\in [n].\) We call a remnant \(R_j\) a ``bad remnant" if \(\tilde{v}_i(R_j)<\frac{3}{2},\) and a ``good remnant" otherwise. Let \(q\) be the number of bad remnants, and let \(Q\) denote the union of copies in all bad remnants. Each bad remnant has lost value at least \(2-\frac{3}{2}=\frac{1}{2}\) from \(D,\) and also \(\tilde{v}_i(D)=\sum_{j=1}^b\tilde{v}_i(D_j)< \frac{3}{2}b.\) Thus,
    \begin{equation}\label{eq:q-upper-bound}
        \frac{1}{2}q<\frac{3}{2}b  \implies q < 3b.
    \end{equation}
    Now let \(T=\sum_{g\in Q}\tilde{v}_i(g)\) be the total value of all the bad remnants. Each original bundle \(P_i\) had utility at least 2, and the total value lost was strictly less than \(\frac{3}{2}b.\) Thus,
    \begin{equation}\label{eq:T-lower-bound}
        T>2q-\frac{3}{2}b.
    \end{equation}
    
    \textbf{Case 1: }\(q\leq b.\) Since \(n-q\geq n-b,\) we use exactly \(n-b\) of the copy-feasible good remnants as our bundles, and allocate the leftover goods arbitrarily while maintaining copy-feasibility (this is always possible as we can assign copies to distinct bundles since \(n-b\geq 2\)).
    
    \textbf{Case 2: } \(q>b.\) Let \(s:=q-b.\) We have exactly \(n-q\) copy-feasible good remnants which we can use as our bundles. From the goods in the bad remnants \(Q,\) we want to form an additional \(s\) copy-feasible bundles of value \(\geq \frac{3}{2}.\) 

    Observe that from Eq.~\ref{eq:q-upper-bound}, we have \(q-b<2b\implies b>s/2,\) and thus applying Eq.~\ref{eq:T-lower-bound}, we have
    \begin{align*}
    T>2q-\frac{3}{2}b = 2s+(2-\frac{3}{2})b >2s+\frac{1}{2}\cdot s/2 = \frac{9}{4}s.
    \end{align*}
    If \(s\geq 2,\) we can apply Lemma~\ref{lemma:load-balancing} to the goods in the bad remnants \(Q\) to obtain \(s\) copy-feasible bundles, each of value at least \(\frac{3}{2}.\)

    If \(s=1,\) then, \(q=b+1.\) If \(b\geq 2,\) choose a maximal copy-feasible subset of the bad remnants. This gives a bundle of value at least
    \[
    \frac{T}{2}>\frac{2(b+1)-\frac{3}{2}b}{2}=1+\frac{b}{4}\geq \frac{3}{2},
    \]
    where the first inequality is obtained using Eq.~\ref{eq:T-lower-bound}.

    It remains to handle \(b=1\) and \(q=2.\) If the two bad remnants are nonadjacent in the cyclic order, their union \(Q\) contains at most one copy of every good. Hence \(Q\) forms a copy-feasible bundle, and by Eq.~\ref{eq:T-lower-bound}, it has a value of \(T>4-\frac{3}{2}>\frac{3}{2}.\) If they are adjacent, say $P_{j-1}=(B_{j-1},1)\cup(B_{j},2)$ and $P_{j}=(B_{j},1)\cup(B_{(j\!\!\mod n)+1},2)$, the only components containing duplicates are the shared bundles \(B_{j}\). Since the removed bundle \(D_1\) is copy-feasible, at least one copy of every good in \(B_{j}\) remains. These (distinct) copies contribute value at least \(v_i(B_{j})\geq 1.\)
    
    Now, observe \((B_{j-1},1)\) and \((B_{j+1},2)\) do not share any copies. Let $B'= (B_{j-1},1)\cup(B_{j+1},2)$. We have \(\tilde{v}_i(B'\setminus D_1)>2-\frac{3}{2}=\frac{1}{2}.\) Thus, combined with one surviving copy of each good from \(B_j\), we can form a single copy-feasible bundle of value at least \(1+\frac{1}{2}=\frac{3}{2},\) completing the \(s=1\) subcase.
    
    In all cases, we have obtained exactly \(n-b \geq 2\) pairwise disjoint copy-feasible bundles, each of value at least \(\frac{3}{2}.\) All unallocated goods can be arbitrarily included among the \(n-b\) bundles while maintaining copy-feasibility, which is always possible as we can assign copies to distinct bundles since \(n-b\geq 2\).
\end{proof}

\begin{lemma}[\cite{journals/isci/Aigner-HorevS22}]\label{lemma:matching}
    The threshold graph \(G_{N',X}(3/2)\) in Line~\ref{line:graph} of Algorithm~\ref{alg:main} always contains a non-empty envy free matching.
\end{lemma}
\textit{Proof-Sketch.} The lone divider $i\in N'$ values every bundle $X_k$ at least $3/2$. Thus,  $|\Gamma(N')|\geq|N'|$, where \(\Gamma(N')\) denotes the set of bundles adjacent to \(N'\) in \(G\). By the nonempty envy-free matching criterion of
\citet[Corollary~1.4(b)]{journals/isci/Aigner-HorevS22}, $G$ admits a nonempty envy-free matching.

\begin{lemma}\label{lemma:last-agent}
    In Line~\ref{line:last-agent} of Algorithm~\ref{alg:main}, the last agent (if any) receives a bundle \(S\) worth value at least \(\frac{3}{2}\) to them.
\end{lemma}
\begin{proof}
    Let the last agent be \(i.\) Now since the duplicated goods \(\tilde{M}\) had total value at least \(2n,\) and \(n-1\) bundles of value at most \(\frac{3}{2}\) have been taken away, we have \(\tilde{v}_i(\tilde{M}')\geq 2n-(n-1)\cdot \frac{3}{2}=\frac{n+3}{2}.\) Since \(S\subseteq \tilde{M'}\) is a maximal copy-feasible subset, it contains exactly one copy of every remaining good in \(\tilde{M}',\) so \(\tilde{v}_i(S)\geq \tilde{v}_i(\tilde{M}')/2\geq \frac{n+3}{4}\geq \frac{3}{2}\) (since \(n\geq 3\)).
\end{proof}


\begin{theorem}\label{thm:main}
    In any 2-sharing allocation instance with a sharing cost of at most \(\frac{1}{3}\), an MMS allocation always exists.
\end{theorem}
\begin{proof}[Proof of Theorem~\ref{thm:main}]
    For \(n\leq 2\), the theorem is immediate. Consider \(n\geq 3\). Next, apply Algorithm~\ref{alg:main}. Lemmas~\ref{lemma:main} and \ref{lemma:matching} establish that, at each iteration, a non-empty $3/2$-threshold envy-free matching is possible. After each iteration of the while loop, the number of unassigned agents \(N'\) decreases by at least 1, so it must terminate after at most $n-1$ iterations. The last remaining agent \(i\) receives a bundle \(B_i\) such that \(\tilde{v}_i(B_i)\geq \frac{3}{2}\) using Lemma~\ref{lemma:last-agent}. Therefore, Algorithm~\ref{alg:main} obtains a complete copy-feasible allocation of \(\tilde{M}\) where every agent receives value at least \(\frac{3}{2}=\frac{1}{1-\frac{1}{3}}.\) By Lemma~\ref{lemma:duplication}, this implies that a 2-sharing MMS allocation exists for \(I\) with sharing cost \(\frac{1}{3}.\) The same allocation also satisfies MMS for every smaller nonnegative sharing cost. This completes the proof. 
\end{proof}

\section{Exact MMS for three agents via 2-sharing under equal-share costs}\label{sec:n=3}

We show the existence of 2-sharing MMS allocations under equal-share costs, when \(n=3.\)

\begin{theorem}\label{thm:three-agents}
For three agents with nonnegative additive valuations, a $2$-sharing MMS allocation exists under equal-share costs.
\end{theorem}

\begin{proof}
Let $N=\{1,2,3\}$, and let $(X_1,X_2,X_3)$ be an MMS partition of agent~1. We say $X_j$ is \textit{acceptable} to agent~$i$ if $v_i(X_j)\geq \MMS_i$. All three bundles are acceptable to agent~1. Each other agent has at least one acceptable bundle, since
\[
\max_{j\in[3]}v_i(X_j)
\geq \frac{v_i(M)}{3}
\geq \MMS_i.
\]

If there exist distinct bundles $X_{j_2}$ and
$X_{j_3}$ acceptable to agents~2 and~3,
respectively, give these agents their corresponding
bundles and give the remaining bundle to agent~1.
This is an MMS allocation without sharing. Otherwise, agents~2 and~3 must have the same unique
acceptable bundle, say $X_3$ wlog. Then for each $i\in\{2,3\}$, \(X_1\) is unacceptable, and additivity gives
\[
v_i(X_2\cup X_3)
=v_i(M)-v_i(X_1)
>3\MMS_i-\MMS_i
=2\MMS_i.
\]
Give $X_1$ exclusively to agent~1 ensuring $u_1(A)=v_1(X_1)\geq \MMS_1,$ and share every good in
$X_2\cup X_3$ equally between agents~2 and~3.
Each good has at most two recipients: $u_i(A)=\frac12v_i(X_2\cup X_3)>\MMS_i \text{ for all }i\in\{2,3\}.
$
Hence, the allocation satisfies MMS.
\end{proof}



\section{Impossibility of Exact MMS even with Equal-Share Costs}\label{sec:impossibility}
We now show that equal-share costs impose a fundamental limit to restoring MMS fairness in $k$-sharing settings. We prove that, for every $k\geq1$ and $n\geq(k+1)^2$ (i.e. \(k\leq \sqrt{n}-1\)) there is a strictly positive additive valuation instance with only two valuation types that admits no $k$-sharing MMS allocation under equal-share cost. In particular, pairwise sharing can fail for nine agents under equal-share cost, contrasting with our universal guarantee when the sharing cost is at most one third.

We construct a matrix-based instance that accommodates fractional allocation patterns permitted by sharing. The values are structured such that every hypothetical shared allocation satisfying MMS is forced to have vanishing mixed differences (using Lemma~\ref{lem:digits}), and turns out to be incompatible with the sharing limit. In other words, there is no allocation that ensures MMS for all agents.


\begin{restatable}{lemma}{digits}\label{lem:digits}
Let $Q\ge2$ and $p\ge1$ be integers and suppose that \(A,c_0,\ldots,c_{p-1}\) are integers satisfying
\[
A Q^p+\sum_{e=0}^{p-1}c_eQ^e=0 \text{ and } |c_e|\le Q-1\quad \text{for each } e\in\{0,\ldots,p-1\}.
\]
Then, $A=0$ and $c_e=0$ for every $e$.
\end{restatable}

\begin{theorem}\label{thm:impossibility}
    For $k\ge 1$ and $n\ge (k+1)^2$, there exist instances with $n$ additive agents that admit no exact MMS for a $k$-sharing allocation with equal-share cost.
\end{theorem}
\begin{proof}
   Consider a set $N$ of $n$ agents and $n^2$ goods, arranged as $n\times n$ matrix, $M=\{g_{ab}:a,b\in[n]\}$. Let $x^i_{ab}$ denote the multiplicative factor by which the utility derived from the good $g_{ab}$ changes for agent $i$ upon assigning the good to one or more agents. Each $x^i_{ab}$ is either $0$ ($g_{ab}$ is not allocated to agent $i$) or $1/s$ for some integer $s\le k$ (the number of agents who share $g_{ab}$, including agent $i$). For ease of presentation, we define non-negative integers $y^i_{ab}$:
\begin{equation}\label{eq:y}
y^i_{ab}=Dx^i_{ab}, \qquad \text{where } D=lcm(1,\ldots,k).
\end{equation}
 Since $D$ is the lcm, that is, divisible by each integer $s\in\{1,\ldots,k\}$,
\begin{equation}\label{eq:integer-shares}
y^i_{ab}\in\{0,1,\ldots,D\},\qquad \text{and}\qquad 
\sum_{i\in [n]}y^i_{ab}=D\quad \forall a,b\in[n].
\end{equation}
Consider $r=k+1$ row-type agents, denoted as $\Rset$, and the remaining $n-r$ column-type agents, denoted as $\Cset$. The valuations for each agent $i\in N$:
\begin{equation}\label{eq:valuations}
v_i(g_{ab})=
\begin{cases}
Lw_{ab}+h_b,&i\in\Rset,\\
Lw_{ab}+h_a,&i\in\Cset.
\end{cases}
\end{equation}
where, $L=Dn(n-1)+1$, $w_{ab} = Q^{(n-1)^2} + d_{ab}$, $Q=2D+1$, and
\begin{equation}\label{eq:dab}
\begin{aligned}
&d_{ab}=Q^{(n-1)(a-1)+(b-1)}, \forall a,b\in [n-1], \quad d_{nn}=\sum_{a'=1}^{n-1}\sum_{b'=1}^{n-1}d_{a'b'},\\
&d_{an}=-\sum_{b'=1}^{n-1}d_{ab'}, \forall a\in[n-1],\quad d_{nb}=-\sum_{a'=1}^{n-1}d_{a'b}, \forall b\in[n-1].
\end{aligned}
\end{equation}
The values of $d_{ab}$ are defined such that exponents in $Q^{(n-1)(a-1)+(b-1)}$ for all $a,b\in [n-1]$ are distinct numbers in $\{0,1,\ldots,(n-1)^2-1\}$, each occurring exactly once. Note $\sum_{a'=1}^n\! d_{a'b}=0$ (zero column-sum) and $\sum_{b'=1}^n d_{ab'}=0$ (zero row-sum). 

For \(a,b<n, d_{ab}>0\) so \(w_{ab}>0.\) Moreover we can verify that \(\sum_{a'=1}^{n-1}d_{a'b}<Q^{(n-1)^2}\) and \(\sum_{b'=1}^{n-1}d_{ab'}<Q^{(n-1)^2},\) hence \(w_{nb}=Q^{(n-1)^2}+d_{nb}>0\) and \(w_{an}=Q^{(n-1)^2}+d_{an}>0.\) Thus, \(w_{ab}\geq 1\) for all \(a,b\) (since \(w_{ab}\) is an integer), which implies $v_i(g_{ab})\geq L-1>0$ for all $a,b$. Moreover, 
\begin{equation}\label{eq:base-sums}
\sum_{b'=1}^n w_{ab'}=nQ^{(n-1)^2}\ \forall a\in[n] \text{ and } \sum_{a'=1}^n w_{a'b}=nQ^{(n-1)^2}\ \forall b\in[n]\end{equation}
The values of $h_j$ are assigned such that $\sum_{j=1}^n h_j=0$, as:
\begin{equation}\label{eq:h}
h_1=n-1,\qquad h_2=\cdots=h_n=-1.
\end{equation} 
Now, for each row-value agent $i\in \mathcal{R}$, each row $a\in[n]$ is worth:
\[
\sum_{b'=1}^n v_i(g_{ab'})
=L\sum_{b'=1}^n w_{ab'}+\sum_{b'=1}^n h_{b'}
=nLQ^{(n-1)^2}.
\]

Similarly, for a column-type agent $i\in \mathcal{C}$, each column $b\in[n]$ is
\[
\sum_{a'=1}^n v_i(g_{a'b})
=L\sum_{a'=1}^n w_{a'b}+\sum_{a'=1}^n h_{a'}
=nLQ^{(n-1)^2}.
\]
Summing it up, for each agent $i\in N$, total value of all $n^2$ goods is
\[
v_i(M)=\sum_{a'=1}^n\sum_{b'=1}^n v_i(g_{a'b'})
=n^2LQ^{(n-1)^2}.
\]
Let the MMS value of an agent $i$ is represented as $\mu_i$. For a row-type agent, the partition of all goods into the $n$ rows certifies $\mu_i\ge nLQ^{(n-1)^2}$ since each row is worth $nLQ^{(n-1)^2}$. For a column-type agent, the partition into the $n$ columns gives the
same lower bound on $\mu_i$. Since the total value of all $n^2$ goods for any agent is $n^2LQ^{(n-1)^2}$, the least-valued bundle of any $n$-partition is worth at most the average, so $\mu_i\le v_i(M)/n=nLQ^{(n-1)^2}$. Thus,
\begin{equation}\label{eq:exact-mms}
{\mu_i=nLQ^{(n-1)^2}\quad\text{for every agent }i\in N.}
\end{equation}
\textbf{We claim that no MMS allocation exists for this instance of the problem}, even after allowing $k-$sharing with equal-share costs, whenever $n\geq (k+1)^2$, i.e. $k\leq \sqrt{n}-1$. Suppose, for a contradiction, there exists an allocation $A=(A_1,\ldots,A_n)$ in the equal-share cost $k$-sharing setting, satisfying $u_i(A)\geq nLQ^{(n-1)^2}$ for every agent $i\in N$. Since the utility agent $i$ derives from a good $g_{ab}$ after sharing can be written as $x^i_{ab}v_i(g_{ab})=y^i_{ab}v_i(g_{ab})/D$ (using Eq.~\ref{eq:y}), MMS fairness of $A$ implies:
\begin{equation}\label{eq:mms}
Du_i(A)=\sum_{a=1}^n\sum_{b=1}^n v_i(g_{ab})y^i_{ab}=LW_i+\eta_i\geq DnLQ^{(n-1)^2}.
\end{equation}
\begin{equation}\label{eq:base-and-eta}
\text{where, } W_i=\sum_{a,b=1}^n w_{ab}y^i_{ab},\qquad
\eta_i=
\begin{cases}
\displaystyle\sum_{a=1}^n\sum_{b=1}^n h_b y^i_{ab},&i\in\Rset,\\[0.6em]
\displaystyle\sum_{a=1}^n\sum_{b=1}^n h_a y^i_{ab},&i\in\Cset.
\end{cases}
\end{equation}
For $i\in\Rset$, the values of $h_j$ (Eq.~\ref{eq:h}) yields
\begin{equation}\label{eq:eta}
\eta_i=(n-1)\sum_{a=1}^n y^i_{a1}
-\sum_{a=1}^n\sum_{b=2}^n y^i_{ab}.
\end{equation}
Both first and second terms lie in $[0,Dn(n-1)]$: the first contains $n$ entries, each at most $D$, multiplied
by $n-1$; the second contains $n(n-1)$ entries, each at most $D$.
Therefore, the difference has an absolute value at most $Dn(n-1)$.
For $i\in\Cset$, the same calculation applies with rows and columns
interchanged. Hence, 
\begin{equation}\label{eq:eta-bound}
|\eta_i|\le Dn(n-1)=L-1\qquad \text{for all } i\in N.
\end{equation}

Combining Eqs~\ref{eq:mms} and \ref{eq:eta-bound}, we obtain $W_i\ge DnQ^{(n-1)^2}-\frac{L-1}{L}$. Since $W_i$ is an integer, this implies $W_i\ge DnQ^{(n-1)^2}$ for every agent. 
Note that the sum of all $W_i$ values over all agents is
\begin{eqnarray}
  \sum_{i\in N}W_i =\sum_{a,b}w_{ab}\sum_{i\in N}y^i_{ab}
&=&\sum_{a,b}w_{ab} D \quad (\text{by Eq.~\ref{eq:integer-shares}})\nonumber\\
&=&Dn^2Q^{(n-1)^2} \quad (\text{by Eq.~\ref{eq:base-sums}}).\nonumber  
\end{eqnarray}

There are $n$ agents, each with $W_i\ge DnQ^{(n-1)^2}$, and the sum is exactly
$Dn^2Q^{(n-1)^2}$. Therefore, \
\begin{equation}\label{eq:base-equality}
{W_i=DnQ^{(n-1)^2}\quad\text{for every }i\in N.}
\end{equation}
Therefore, we can rewrite it by expanding $W_i-DnQ^{(n-1)^2}=0$ as:
\begin{equation}\label{eq:encoded-identity}
Q^{(n-1)^2}\left(\sum_{a,b}y^i_{ab}-Dn\right)
+\sum_{a,b<n}d_{ab}(y^i_{ab}-y^i_{an}-y^i_{nb}+y^i_{nn})=0.
\end{equation}
Since $y^i_{ab}\in\{0,1,\ldots, D\}$,
\[
-(Q-1)= -2D\le y^i_{ab}-y^i_{an}-y^i_{nb}+y^i_{nn}\le2D=Q-1.
\]
Since $d_{ab}=Q^{(n-1)(a-1)+(b-1)}\forall a,b<n$, Lemma~\ref{lem:digits} on Eq.~\ref{eq:encoded-identity} yields
\begin{equation}\label{eq:y-rigidity}
(y^i_{ab}-y^i_{an}-y^i_{nb}+y^i_{nn})=0\quad \forall a,b<n,\quad \text{and} \quad
\sum_{a,b}y^i_{ab}-Dn =0.
\end{equation}
Dividing Eq.~\ref{eq:y-rigidity} by $D$ implies
\begin{equation}\label{eq:x-rigidity}
x^i_{ab}=x^i_{an}+x^i_{nb}-x^i_{nn} \quad \forall a,b<n,\quad \text{and} \quad \sum_{a,b}x^i_{ab}=n.
\end{equation}
Also, $x^i_{ab}=x^i_{an}+x^i_{nb}-x^i_{nn}$ trivially holds when $a=n$ or $b=n$.  

\textbf{For each agent $i\in N$, there exist some $e,f$ such that $x^i_{ef}=0$}. Indeed, if all its
$n^2$ entries were positive, each would be at least $1/k$, and hence, the sum would be $\sum_{a,b}x^i_{ab}\ge\frac{n^2}{k}>n$
contradicting \eqref{eq:x-rigidity}.

Let $(e,f)$ be such a reference point in the matrix $x^i$ for agent $i$.
\begin{align*}
&x^i_{a f}+x^i_{e b}-x^i_{ef}\nonumber\\
&=(x^i_{an}+x^i_{n f}-x^i_{nn})
 +(x^i_{en}+x^i_{n b}-x^i_{nn})-(x^i_{en}+x^i_{n f}-x^i_{nn})\nonumber\\
&=x^i_{an}+x^i_{nb}-x^i_{nn}=x^i_{ab}.
\end{align*}
Since $x^i_{ef}=0$, we obtain $x^i_{af}+x^i_{eb}=x^i_{ab}$ for any $a,b$. This row-column structure is also the zero-variation special case of the structural decomposition in \cite{hutter2020estimation}. Now, summing it over all $a,b$,
\begin{eqnarray}
&& \sum_{ab} x^i_{af}+\sum_{ab} x^ i_{eb}=\sum_{ab} x^i_{ab}\nonumber\\
&\Rightarrow& n\sum_{a=1}^n x^i_{af}+n\sum_{b=1}^n x^i_{eb}=n\qquad (\text{by Eq.~\ref{eq:x-rigidity}})\nonumber\\
&\Rightarrow& \sum_{a=1}^n x^i_{af}+\sum_{b=1}^n x^i_{eb}=1.\label{eq:mixed_unit}
\end{eqnarray}
Thus, the reference column, $f$, and reference row, $e$, together contain one unit of allocation fraction and
their intersection is zero.

Now let $e(i),f(i)$ be the reference point for each agent $i$, where $x^i_{e(i)f(i)}=0$. Further, since each good is completely allocated: $\sum_i x^i_{ab}=1$ for each $a,b$. Therefore, summing $x^i_{af(i)}+x^i_{e(i)b}=x^i_{ab}$ over all $i\in N$ gives:
\begin{equation}
  \sum_i x^i_{af(i)}+\sum_i x^i_{e(i)b}=\sum_i x^i_{ab} = 1 
\end{equation}
Note that, for a fixed $b$, the value $\sum_i x^i_{af(i)}(=1-\sum_i x^i_{e(i)b})$ is the same for all $a$. Therefore, let us define $t\in[0,1]$ such that
\begin{equation}\label{eq:t}
    \sum_i x^i_{af(i)}=t\ \forall a\in[n]\text{ and }\sum_i x^i_{e(i)b}=(1-t)\  \forall b\in[n].
\end{equation}

We subsequently show that no value of $t$ ensures MMS fairness for all the agents. Before that, recall, since $W_i=DnQ^{(n-1)^2}$ and $\sum_b h_b=0$, we have\\ $u_i(A)-\mu_i = \sum_{ab}h_bx^i_{ab}= \sum_{ab}h_b(x^i_{e(i)b}+x^i_{af(i)}) = \sum_{ab}h_b(x^i_{e(i)b})$, where $x^i_{e(i)f(i)}=0$. Therefore, for any row-type agent $i\in \mathcal{R}$,
\begin{eqnarray}
    \sum_{ab}h_b\ x^i_{e(i)b} &=& (n-1)\sum_a(x^i_{e(i)1}) -\sum_a\sum_{b=2}^n(x^i_{e(i)b})\nonumber\\
    &=&n^2 x^i_{e(i)1} - n \sum_b x^i_{e(i)b}
\end{eqnarray}
Since we have assumed $u_i(A)\geq \mu_i$, the following should hold $nx^i_{e1}-\sum_b x^i_{eb}\geq 0$ for $i\in \mathcal{R}$. Therefore, if $\sum_b x^i_{e(i)b}>0$, then $x^i_{e(i)1}$ has to be positive, that is, $x^i_{e(i)1}\geq 1/k$, since $x^i_{ab}\in\{0, \frac{1}{k}, \frac{1}{k-1}, \ldots, 1\}$. In other words, a row-type agent with a positive value in row $e$ in any column $b$ implies a positive value at $(e,1)$, when $x_{ef}=0$. Similarly, for a column agent $i\in \mathcal{C}$ with $x^i_{e(i)f(i)}=0$, a positive value on column $f(i)$, $\sum_a x^i_{af(i)}>0$, implies $x^i_{1f(i)}\geq 1/k$. Overall,
\begin{eqnarray}
\text{For } i\in\Rset,\ \sum_b x^i_{e(i)b}>0&\ \Longrightarrow\ x^i_{e(i)1}\ge1/k,\nonumber\\
\text{For } i\in\Cset,\ \sum_a x^i_{af(i)}>0&\ \Longrightarrow\ x^i_{1f(i)}\ge1/k. \label{eq:row1col1}
\end{eqnarray}

\noindent Now we look at the following two cases in Eq.~\ref{eq:t}:\\
\noindent \textbf{Case 1: $t=0$}. This implies that $\sum_{i}x^i_{e(i)b}=1$ for every column $b$ and $x^i_{af(i)}=0$ for every agent $i$ and row $a$. Hence, $\sum_a x^i_{af(i)}=0$ for each agent $i$. By Eq.~\ref{eq:mixed_unit}, $\sum_b x^i_{e(i)b}=1$ for each $i$. This implies $x^i_{e(i)1}\geq 1/k$ for all the $k+1$ row-type agents. Thus,
\[1=\sum_{i}x^i_{e(i)1}\geq \sum_{i\in\mathcal{R}}x^i_{e(i)1}\geq (k+1)/k >1.\quad \text{Contradiction!}\]
\noindent \textbf{Case 2: $t>0$}. Since $ \sum_i x^i_{af(i)}=t>0$ for every $a$, the following holds: $\sum_i \sum_{a=1}^n x^i_{af(i)}=nt$ and $\sum_i x^i_{af(i)}=t\geq 1/k$ for each $a\in[n]$.

For each $i\in \mathcal{R}$, $\sum_a x^i_{af(i)}\leq 1$ (by Eq.~\ref{eq:mixed_unit}). Since $|\mathcal{R}|=k+1$, we obtain $\sum_{i\in\mathcal{R}}\sum_a x^i_{af(i)}\leq (k+1)$.

For each $i\in\mathcal{C}$, $\sum_a x^i_{af(i)} \leq k x^i_{1f(i)}$ (by Eq.~\ref{eq:row1col1}). If the left-hand side is zero, the inequality follows from non-negativity. Otherwise, Eq.~\ref{eq:row1col1} gives \(\sum_a x^i_{af(i)}\leq1\leq kx^i_{1f(i)}\). This implies $\sum_{i\in\mathcal{C}} \sum_a x^i_{af(i)}\leq k \sum_{i\in\mathcal{C}}x^i_{1f(i)}\leq k\sum_i x^i_{1f(i)} \leq kt$. Therefore, summing over all agents and all rows, we get:
\begin{eqnarray}
    nt= \sum_i \sum_{a=1}^n x^i_{af(i)} &=& \sum_{i\in\mathcal{R}}\sum_a x^i_{af(i)} + \sum_{i\in\mathcal{C}} \sum_a x^i_{af(i)}\nonumber\\ &\leq& (k+1)+kt\nonumber
\end{eqnarray}
\begin{eqnarray}
    \Rightarrow (k+1)&\geq& (n-k)t\nonumber\\
    &\geq& ((k+1)^2-k)/k, \text{ since $n\geq (k+1)^2$ and $t\geq 1/k$}\nonumber \\
    \Rightarrow k(k+1)&\geq& k^2 +k+1 \text{ Contradiction!} \nonumber
\end{eqnarray}
Therefore, no such $t$ exists. This completes the proof.
\end{proof}

\section{Conclusion}

Our results establish both the power and the limitations of cost-sensitive sharing for restoring exact MMS fairness in multi-agent environments. Under nonnegative additive valuations, pairwise sharing guarantees exact MMS when the sharing cost is at most $1/3$; for three agents, this guarantee extends to costs of at most $1/2$. Under equal-share costs, however, for every $n\ge 4$ agents and sharing limit $1\le k\le\sqrt{n}-1$, there are strictly positive additive instances admitting no $k$-sharing MMS allocation. Together, these results show that both the sharing limit and the sharing cost shape the possibilities and limitations of restoring exact MMS fairness in multi-agent environments.

Interestingly, our impossibility construction connects the shared and classical settings: taking $k=1$ yields an alternative MMS counterexample for every $n \ge 4$ agents. Thus, our construction refutes the universal existence of MMS caused by indivisibility and demonstrates that the impossibility is retained for equal-share cost under a low sharing limit.

This work leaves open natural questions about the boundary between the possibility and impossibility regimes. In particular, for \(5\leq n\leq 8,\) do 2-sharing MMS allocations exist under equal-share costs? What is the precise threshold in sharing cost permissible so that exact 2-sharing MMS allocations exist for all \(n\)?



\section{AI Declaration}
The authors used AI tools to assist with improving the writing of this manuscript. GPT-6 Astra assisted in developing the proof of the \(1/3\) sharing cost existence result. The authors have independently checked all arguments and take full responsibility for the accuracy and presentation of all content in the manuscript.






\bibliographystyle{ACM-Reference-Format} 
\bibliography{references}

\clearpage
\appendix
\section{Complete Proofs}~\label{appendix}
\scale*
\begin{proof}
    Keep each agent's original benchmark $\MMS_i^n(M)$ fixed throughout the reductions. At any stage, if at most on agent remains, assign all remaining goods to that agent (or to any original agent if none remains) and stop. Agents with zero MMS can be assigned empty bundles and removed without decreasing the MMS of the remaining agents. Hence, we assume all remaining agent have strictly positive MMS values.
    
    Suppose \(v_i(g)\geq \MMS_i^n(M)\) for some \(i\in N, g\in M.\) Assign \(g\) to \(i,\) and remove both \(i\) and \(g.\) Let \((A_1,\dots,A_n)\) be an MMS partition for any remaining agent $j \in N\setminus \{i\}$ and assume WLOG \(g\in A_n.\) Then \((A_1, \dots, A_{n-2}, A_{n-1}\cup (A_n\setminus \{g\}))\) is an \((n-1)\)-partition for agent \(j\) with minimum value at least \(\MMS_j^n(M)\). In other words, $\MMS_j^{n-1}(M \setminus \{g\}) \geq \MMS_j^n(M)$ for all $j \in N\setminus \{i\}$.

    The same merging argument applies to the current instance at every subsequent reduction. Repeating this reduction yields an instance \(I'=(N',M',v)\) where \(v_i(g)<\MMS_i^n(M)\) for all \(i\in N',g\in M',\) and \(\MMS_i^{|N'|}(M')\geq \MMS_i^n(M)\) for all \(i\in N'\). By scale invariance, which also holds for \(k\)-sharing allocations~\cite{journals/mor/GhodsiHSSY21,conf/wine/FeigeST21,conf/ifaamas/SalavcovaCB26}, we normalize each remaining agent's valuations as $v_i'(g) = \frac{v_i(g)}{\MMS_i^{|N'|}(M')}$ so that $\MMS_i^{|N'|}(M')=1$ under $v'$ for all \(i\in N'\).  Then, by the previous argument \(v_i'(g)<1\) for all \(i\in N',g\in M'.\) This is a normalized instance, to which the assumed algorithm applies. Combining its allocation with the goods assigned to the removed agents gives a \(k\)-sharing MMS allocation for the original instance.
\end{proof}

\valuebound*
\begin{proof}
    Define an allocation \(A=(A_1,\dots,A_n)\) of the original instance \(I\) by setting \(g\in A_i \iff (g,j)\in B_i\) for some \(j\in \{1,2\}.\) Since \(B\) is complete, \(A\) is complete, and clearly it satisfies \(|N_g(A)|\leq 2\) for all \(g\in M,\) so \(A\) is a valid 2-sharing allocation. Moreover, under sharing cost \(t,\) we have
    \begin{align*}
        u_i(A)&=\sum_{g\in A_i}(1-t)\cdot v_i(g) =(1-t)\sum_{g\in B_i}\tilde{v}_i(g) \geq 1 = \MMS_i.
    \end{align*}
    where the first equality holds since \(A\) is fully shared, and the second equality holds due to the copy-feasibility of \(B.\)
\end{proof}

\digits*
\begin{proof} When $p=1$, the equation $c_0= -AQ$ implies $c_0=0$ since $c_0, Q$, and $A$ are integers, $Q\geq 2$ and $-(Q-1)\leq c_0\leq Q-1$.

Consider integers $Q\ge2$, $p>1$, $A$, and $c_e$ such that $|c_e|\leq Q-1$ for each $e\in\{0,1,\ldots,p-1\}$, and
\begin{eqnarray}
A Q^p+\sum_{e=0}^{p-1}c_eQ^e=0\nonumber\\
\Rightarrow c_0=-(c_1Q^1+\ldots+c_{p-1}Q^{p-1}+ AQ^p)\label{eq:c0}.
\end{eqnarray}
Eq.~\ref{eq:c0} implies that $c_0$ is divisible by $Q$. Since $-(Q-1)\le c_0\le Q-1$, the only possibility is $c_0=0$. Substituting $c_0=0$, the following holds:
\begin{eqnarray}
(c_1Q^1+\ldots+c_{p-1}Q^{p-1}+ AQ^p)=0\nonumber\\
\Rightarrow c_1Q^1 = -(c_2Q^{2}+\ldots+c_{p-1}Q^{p-1}+ AQ^p)\label{eq:c1}.
\end{eqnarray}
Eq.~\ref{eq:c1}, along with the facts that $Q\neq 0$, and $|c_1|\leq Q-1$, imply $c_1=0$. Repeating this argument gives $c_0=\cdots=c_{p-1}=0$. Finally, we obtain $AQ^p=0$. Since $Q\neq 0$, we have $A=0$.
\end{proof}

\end{document}